\documentclass{aa}
\usepackage{natbib}
\bibpunct{(}{)}{;}{a}{}{,}

\usepackage{graphicx}
\usepackage{txfonts}
\usepackage{amsmath}
\usepackage{xcolor}
\usepackage{enumitem}
\usepackage{hyperref}
\hypersetup{
    colorlinks,
    linkcolor={red!50!black},
    citecolor={blue!50!black},
    urlcolor={blue!80!black}
}
\usepackage{cleveref}
\usepackage{bm}
\usepackage{float}

\newcommand{\kms}{\,\rm km/s}
\newcommand{\Mpc}{\,{\rm Mpc}}
\newcommand{\Gpc}{\,{\rm Gpc}}
\newcommand{\Mpch}{\,\Mpc/h}
\newcommand{\Gpch}{\,\Gpc/h}
\newcommand{\Msh}{\,{\rm M}_\odot/h}

\newcommand{\mLCDM}{\Lambda{\rm CDM}}
\newcommand{\LCDM}{$\Lambda{\rm CDM}$}
\newcommand{\Hamlet}{{\scshape Hamlet}}
\newcommand{\resp}{resp.}
\newcommand{\ie}{i.e.,}
\newcommand{\eg}{e.g.,}

\renewcommand{\d}{{\rm d}}
\newcommand{\vx}{\bm{x}}
\newcommand{\vy}{\bm{y}}

\newcommand{\ntobs}{\bar{n}_{\rm obs}}
\newcommand{\Rl}{\mathcal{R}}

\newcommand{\RlB}{\Rl_{\bf B}}
\newcommand{\RlD}{\Rl_{\bf D}}

\newcommand{\Bi}{B^{(i)}}

\newcommand{\chidof}{\chi^2}

\newcommand{\DG}{\bf D_{\rm G}}
\newcommand{\BF}{{\bf B}}
\newcommand{\BP}{{\bf b}}

\newcommand{\Bpred}{B_{\rm pred}}
\newcommand{\Bmeas}{B_{\rm meas}}

\newcommand{\Bipred}{B^{(i)}_{\rm pred}}
\newcommand{\Bimeas}{B^{(i)}_{\rm meas}}

\newcommand{\mBpred}{\bar{B}_{\rm pred}}
\newcommand{\mchi}{\bar{\chi}^2}

\defcitealias{Duangchan2026}{D26}
\defcitealias{Valade2024}{V24}
\newcommand{\cpa}[1]{\citepalias{#1}}

\newcommand{\ctdts}{\citetalias{Duangchan2026}}

\newcommand{\ctvtf}{\citetalias{Valade2024}}

\begin{document}

   \title{Quantifying the local bulk flow anomaly with \LCDM\ predictions}

   \author{C. Duangchan \inst{1,2}\fnmsep\thanks{Corresponding author}, A. Valade\inst{1, 3, 4} \and N. I. Libeskind \inst{1}
          }

   \institute{Leibniz-Institut für Astrophysik Potsdam (AIP),
              An der Sternwarte 16, 14482 Potsdam, Germany \\ \email{cduangchan@aip.de}
         \and
             Universität Potsdam, Institut für Physik und Astronomie, Karl-Liebknecht-Str. 24-25, 14476 Potsdam, Germany
        \and
            Racah Institute of Physics, Hebrew University, Jerusalem 91904, Israel
        \and
            University of Hamburg, Hamburger Sternwarte, Gojenbergsweg 112, 21029 Hamburg, Germany
             }

   \date{Received; accepted}

  \abstract
   {Recent measurements of the bulk motion of the local Universe show a tension with the Lambda-Cold Dark Matter (\LCDM) model, concentrated near 120–160 \Mpch. It remains unclear whether this tension reflects a genuine cosmological anomaly or catalog-specific effects.}
   {We quantify the goodness of fit of the observed bulk flow under \LCDM{} using three determinations -- not statistically independent, since they share data -- and identify the cosmographic origin of the anomaly by relating the bulk flow to the surrounding gravitational influence.}
   {We analyze $10^5$ randomly picked Milky Way-like observers in the \textsc{HugeMultiDark} $N$-body simulation, ranked by $\chi^2$ agreement with each bulk flow measurement, and measure the alignment between the bulk flow and the gravitational dipole induced by the matter in the surrounding shells across scales.}
   {The measurements of the bulk flow on the largest scales probed to date are in tension with \LCDM{}, while local measurements are in better agreement. The bulk flow profiles share a common dip-and-rise shape peaking around $140\Mpch$. Mock observers reproducing this shape systematically show a misalignment between the total bulk flow at around $60-80\Mpch$ scale and the gravitational pull generated by the shell roughly between 80 and 160 $\Mpch$, followed by a strong realignment beyond this distance. Mapped onto the real Universe, this corresponds to the misalignment of the CfA Great Wall and Coma with the otherwise aligned Great Attractor, Shapley, and Sloan Great Wall.}
   {The local bulk flow magnitude profile is challenging the \LCDM{} prediction. This remarkable profile can be linked to a peculiar alignment of the gravitational sources in the local Universe. Interestingly, the distribution of matter within the sphere over which the bulk flow is measured plays an important role in sourcing it.  Yet, the signal might as well be an artifact due to the sparsity and the anisotropy of the velocity data. The next generation of peculiar velocity surveys is thus to play a decisive role on this matter.}


   \maketitle
   \nolinenumbers

\section{Introduction}\label{sec:intro}

The standard \LCDM{} cosmological model describes a Universe that is statistically homogeneous and isotropic on large scales, with a well-defined non-zero mean density \citep{Friedmann1922}. Locally, statistical deviations from homogeneity are expected and predicted by the theory of structure formation \citep{Peebles1980}. This description was first assumed early in the history of cosmology by \cite{Einstein1917} and later coined under the term of Cosmological Principle by \citet{Milne1933}, where it competed with alternative models, such as the fractal Universe \citep{Joyce2000}. As observations grow in number, depth and coverage, it has become possible to probe the scale at which the Universe turns to homogeneity; however, this is still somewhat controversial (e.g., around 100 Mpc according to \citealt{Scrimgeour2012a} or 200 Mpc according to \citealt{Giani2026})

Yet a number of measurements remain in tension with the Cosmological Principle, or at least our understanding of structure formation, as they show an unexplained anisotropy at distances where, to some extent, we expect the universe to be `smooth'. Such an effect has been observed from the counting of quasars or radio galaxies and in the cosmic microwave background \citep[sec.~2.3.6]{Land-Strykowski2025, DiValentino2025}. Similarly, a persistent excess of motion in the local Universe has been reported in the literature, which is the core of the discussion of this paper.

As the large-scale structure forms, galaxies cease being ``free-falling observers'' but instead experience a differential, density-dependent gravitational acceleration due to the inhomogeneous matter distribution around them. The resulting motion is named the peculiar velocity, and combines with the Hubble flow to determine a galaxy's total motion. Peculiar velocities are promising tracers for probing large-scale inhomogeneities, compared with the counting of luminous objects used to trace the density field. First, peculiar velocities are unbiased tracers of the velocity field (both luminous and dark) and do not suffer, at first order, from any form of galaxy bias \citep{Desjacques2018}. Second, a standard result of linear theory of structure formation is that the velocity field has more power on large scales and less power on small scales than the density field \citep[][eq. 15.52]{Peacock1999}. It follows that the signal stemming from peculiar velocities is more sensitive to the large scales and less so to the small scales.

Applied to peculiar velocities, the Cosmological Principle translates statistical homogeneity and isotropy into statistical immobility on the largest scales. Correspondingly, the magnitude of the mean peculiar velocity in concentric spheres of increasing radii is expected to converge to zero. Given the three-dimensional peculiar velocity field ${\bf v(x)}$, it is defined as
\begin{equation}\label{eq:int_bf}
    \BF(\Rl)=\frac{1}{\tfrac{4}{3}\pi\Rl^3}\int_{|{\bf x}| < \Rl} {\bf v}({\bf x}) \ {\rm d}^3 {\bf x}.
\end{equation}
This quantity, called the bulk flow, is the subject of an extensive literature dating back to the discovery of the Great Attractor in the 1980s \citep{Lynden-Bell1988, Dressler1987}. In the standard picture, the bulk flow of a given sphere is primarily sourced by the mass distribution outside it \citep{Nusser2011a}, which is generally separated into attractors, that pull mass toward them, and repellers, that push mass away from them \citep{Hoffman2017a}.

Estimates of the bulk flow, built on the work of various groups using various methods, yield a radial profile that is generally too flat, \ie{} whose amplitude decreases too slowly with respect to the prediction of \LCDM{}. Within roughly $100\Mpch$\footnote{Cosmological distances are quoted throughout in $\Mpch$. For the reader more used to redshifts, the following correspondences apply: $z(50\Mpch) = 0.017$, $z(120\Mpch)= 0.040$, $z(160\Mpch)= 0.055$, $z(200\Mpch)= 0.067$ and $z(300\Mpch)= 0.100$.} the estimates \citep[e.g.,][]{Nusser2011a,Turnbull2012a,Hong2014,Scrimgeour2016,Qin2018,Qin2019,Boruah2020} are consistent with \LCDM{}, while several works probing beyond $160\Mpch$ \citep[e.g.,][]{Whitford2023,Watkins2023,Watkins2009,Peery2018,Watkins2025} quote tensions above $3\sigma$ \citep[for a recent review, see][]{Tsagas2026}, essentially owing to the remarkably strong pull toward the negative supergalactic X direction.

Several families of solutions have been proposed to resolve this tension. First, anisotropic cosmologies provide a common answer to all cosmic dipoles \citep[for a review, see][sec.~2.3.6]{DiValentino2025}. Second, a revision of the ansatz used to derive peculiar velocities could allow for a faster growth of velocities than is standardly accepted \citep{Pasten2026}. The existence of an extremely massive structure beyond the reach of current surveys can also be invoked \citep{Watkins2025}, although we note that this shifts the tension rather than solving it. This discussion is also tightly connected to work on the local value of the Hubble constant, on its variability across the sky \citep[\eg{}][]{Salzano2025, Boubel2024, Stiskalek2026b, Kalbouneh2026} and on its relationship with a possibly remarkable environment \citep[][]{Hellwing2018a, Stiskalek2025}.

The tension may also emerge from insufficiencies of the data, as measuring peculiar velocities is notoriously challenging. While precise redshifts have been gathered routinely since the 1980s \citep{DeLapparent1986a}, distance measurements remain scarce and noisy. Programs such as CosmicFlows \citep[CF1, CF2, CF3 and CF4,][respectively]{Tully2008a, Tully2013a, Tully2016a, Tully2023a} have compiled thousands of galaxy distance measurements using a variety of distance estimators, including measuring the magnitude of stars at the Tip of the Red Giant Branch (TRGB), Surface Brightness fluctuations (SBF), Supernovae (SN), and scaling relations (i.e., Tully -- Fisher, TF, and Fundamental Plane, FP). The CosmicFlows program is a compilation of other research programs, for example those that assemble more accurate but even scarcer Type~Ia supernova measurements, such as Pantheon \citep{Brout2022, Riess2022}. Below $160\Mpch$, the samples are fairly isotropic and are mostly contained in two catalogs: CF4-TF \citep{Kourkchi2022} and 6dFGRS-PV, the latter restricted to the celestial south \citep{Magoulas2016}. Importantly, current peculiar velocity catalogs become highly uneven in their distribution beyond $160\Mpch$, with well-sampled data reaching $300\Mpch$ only within the SDSS volume \citep{Howlett2022a}. The limited number of velocity surveys of the local Universe is the direct source of large, systematic uncertainties; it has been highlighted that most of the tension stems from a single survey, namely 6dFGRS-PV \citep{Nusser2026b}. Yet, even in the more distant Universe, in which scaling relations applied to groups of galaxies provide velocity measurements, results appear to be in tension with \LCDM{} as well \citep{Pandya2024}.

Given the observational challenges involved (e.g., sparse sampling, large errors, and uneven coverage), several pitfalls can introduce inaccuracies in reported bulk flow measurements. Here we highlight the most important ones, which are addressed in different ways in the literature. The primary source of uncertainty is the imprecise estimation of (proper) distances. These uncertainties enter the reconstruction twice: once in the value of the constraints on the velocity field, and once in the spatial placement of these constraints \citep{Nusser2026}. They also interact directly with selection effects \citep{Percival2026} and with partial sky coverage. Modeling approximations can also introduce spurious biases. One example is the assumption of a linear relation between the observed redshift, the Hubble flow and the radial peculiar velocity, $cz = H_0 d + v_r$, which breaks down at distances of greater than a few tens of $\Mpch$ \citep{Davis2014a}. Another important caveat is the assumption that peculiar velocity uncertainties are Gaussian and symmetric. This approximation generates spurious flows \citep[``breathing modes'' e.g.][]{Hoffman2021}, which has motivated the development of dedicated velocity estimators \citep[\eg{}][]{Sorce2016, Hoffman2021, Watkins2025}. Mistreating either one or several of these effects produces a series of biases that may lead to a systematic overestimation of the bulk flow amplitude \citep{Andersen2016a, Duangchan2026}.

This paper takes a step aside and attempts to unify the vast literature on bulk flow measurements under a single -- simple -- methodology, so as to provide a single figure for the amplitude of the tension today. Furthermore, we identify which cosmographic features may, within \LCDM{}, source the remarkable profile of the measured bulk flows. To do so, \LCDM{} bulk flow predictions from numerical simulations are compared with various measurements of the bulk flow. We first focus on our own estimate of the bulk flow, detailed in \citet{Duangchan2026} (hereafter D26), before opening up to the literature; finally, the \Hamlet{} reconstruction \citep[][hereafter V24]{Valade2024} is used to transfer the findings from random \LCDM{} simulations onto the mapped local cosmic web.

\section{Previous bulk flow estimates}\label{sec:data}

 There are essentially three families of methods used in the literature to measure the bulk flow from peculiar velocities: maximum likelihood methods, minimum variance methods and forward modeling. Essentially, a maximum likelihood analysis determines the 3D velocity field (and hence bulk flow) that maximizes the probability of observing a given set of radial peculiar velocities. A minimum variance method computes the bulk flow by re-weighting each entry in a peculiar velocity catalog such that an uneven, noisy survey measures the exact same bulk flow as a uniform sphere. Lastly, a forward model jointly reconstructs the underlying three-dimensional density and (coupled) velocity fields that best match the data and its errors, allowing the bulk flow to be integrated over any volume.

The main modeling challenges that these methods have to address are discussed supra, and we direct the curious reader to \citet{Whitford2023} and \citet{Duangchan2026} for a more detailed overview. In parallel to methods targeting solely the large-scale bulk flow, techniques that reconstruct the three-dimensional large-scale structure and the velocity field may be used to place constraints on the bulk flow alongside the reconstruction itself \citep[\eg{}][]{Tully2014a, Hoffman2017a, Valade2024, Hoffman2024, Pomarede2026, Stiskalek2026}. While such methods are well suited to identifying attractors and repellers, they assume \LCDM{} as a prior model, which calls for caution when interpreting their deviation with respect to \LCDM{}.

The methods mentioned have been leveraged by several research groups on various datasets. In order to discuss a wide range of bulk flow estimates, we make two strong assumptions: that each measurement consists of a bulk flow magnitude, or of a series of such magnitudes ordered radially, that can be directly compared to \LCDM{} predictions, and that the quoted uncertainties can be treated as the standard deviations of normal errors. This assumption is motivated by the simple fact that the literature reporting the bulk flow claims to do exactly that.

While it enables us to address a large panel of measurements, our approach has several limitations, listed here for clarity.
\begin{itemize}
    \item First, the restriction to the magnitude of the bulk flow discards information on its individual Cartesian components, namely its direction; this greatly simplifies the comparison with simulations, which are not oriented, owing to the randomness of their initial conditions.
    \item Second, the magnitude of a three-dimensional vector does not follow a normal distribution, but rather a Maxwell--Boltzmann one; given that the reported values are larger than the uncertainties, the normal approximation nevertheless remains a reasonable choice.
    \item Third, correlations between radial bins are neglected for a given estimate of the bulk flow, which potentially may increase or lower the reported tension. This correlation has several potential sources, such as the sharing of data, of the estimator, and of approximations on the cosmological model.
    \item Fourth, these methods make various assumptions on the radial-weighting of observational data and the treatment of partial sky-coverage; yet, they all provide an ``effective'' depth at which the bulk flow is compared to \LCDM{}.
    \item  Last, this approach entirely overlooks possible shortcomings and untreated biases in the reported values; addressing these is beyond the scope of this paper.
\end{itemize}

We argue, on the other hand, that all these works explicitly target the reconstruction of the same quantity, namely the large-scale bulk flow of the local Universe, and therefore de facto constitute a reference for newer works. Taking them all at face value allows us, albeit crudely, to marginalize over systematic biases without any prior judgement on the validity of the published results. That said, we exclude works that derive the bulk flow by assuming statistical properties of the velocity field \citep[broadly speaking, field-level inference methods such as][]{Boruah2022, Hoffman2024, Valade2024, Stiskalek2025}. Because of their Bayesian construction, these results are inherently biased toward consistency with the \LCDM{} model of structure formation. Overall, the same series of tests and metrics is applied to three different datasets. For all datasets, the bulk flow is considered at radii spanning from $20\Mpch$ to $200\Mpch$, regularly spaced by $\Delta \Rl = 20\Mpch$.

\subsection{Duangchan 2026}

We first address our own measurements, published in \citet{Duangchan2026}. In that work, a forward-modeling method is employed to jointly fit the radial and bulk flows to the CF4 data in separate shells of thickness $20\Mpch$. The values are then reweighted by the volume of each shell and concatenated to derive the bulk flow in spheres. Finally, the estimate is corrected using a series of realistic mocks that model flux and spatial selection effects.

The method employed in \ctdts\ makes it possible to estimate the entire profile out to the edge of the data. This profile shows an interesting behavior, with a dip at $60\Mpch$ and a rise at $140\Mpch$, where the tension is strongest, followed by a slight decrease out to the edge of the data. The particularity of this behavior is what motivated the present work.

\subsection{Consensus literature}

In order to extend the findings based on \ctdts, we compute a ``consensus estimate'' of the bulk flow profile. Most published estimates are indeed limited to a single value, while a few other publications quote entire bulk flow profiles. Here, 16 published bulk flow estimates, extracted from 14 papers, are projected onto the regular radial segmentation given above. The list of the works used and the projection procedure are detailed in \cref{app:lit}. In essence, a smoothing kernel of $20\Mpch$ is applied, and a loose, data-driven prior is added in order to obtain estimates at poorly sampled distances. While the merging approach is admittedly simplistic, the derivation and study of this consensus bulk flow is one of the major contributions of this work.

The resulting bulk flow profile shows a milder dip-and-rise behavior, but increases consistently with distance. Note that, for consistency, \ctdts\ is not included in the literature sample. Furthermore, reconstruction methods assuming the \LCDM{} structure formation model -- including Wiener filtering and forward-modeling techniques such as \ctvtf\ -- have also been kept out of the literature sample, so as not to bias it toward milder tension.

\subsection{Valade 2024}

Last, the same methodology is applied to the reconstruction of the local three-dimensional density and velocity fields. By design, field-reconstruction techniques fill the absence of observational constraints with \LCDM{}-driven prior knowledge, and thus artificially dampen any tension between data and model. This makes this family of methods relatively unfit for a direct quantification of the tension. Nonetheless, their ability to jointly compute (i) the local bulk flow and (ii) the three-dimensional density field makes it possible to anchor onto the local cosmic web the findings on cosmographic features extracted from random simulations.

We use the \Hamlet{} reconstruction of the CF4 velocity data \cpa{Valade2024}. The choice of a velocity-based reconstruction method, rather than a density-based one \citep[\eg{}][]{McAlpine2025}, is motivated by the higher sensitivity of the former to the large-scale velocity field. \Hamlet{} yields an ensemble of a thousand Monte Carlo bulk flow profiles. These are simply sampled at the positions of the regular radial segmentation, and the uncertainties are computed from the one-point standard deviation across Monte Carlo states, thus neglecting radial correlations within the sample.

\section{Methods}\label{sec:method}

\subsection{\LCDM{} predictions of the bulk flow}

There are several ways to derive \LCDM{} predictions of the bulk flow. In this work, we chose to extract bulk flows from a cosmological numerical simulation, for the reasons discussed below. The \textsc{HugeMultiDark} (HMD) simulation from the \textsc{MultiDark} suite \citep{Riebe2013} satisfies the two key requirements of this analysis in terms of sample size and resolution: a box side of $L_{\rm box} = 4\,\mathrm{Gpc}/h$, and a mass resolution ($M_{\rm particle} = 7.9\times10^{10}\Msh$) sufficient for Milky Way-mass halos to be resolved with roughly $20$ particles. The box size is the most critical requirement, since, in order to faithfully capture bulk flows up to ${\sim}160\Mpch$, the box must be large enough that the relevant large-scale modes are not suppressed by the finite periodic boundary. In a box of side $L_{\rm box}$, modes with wavelengths larger than the box size are absent by construction, artificially reducing power at low $k$ and biasing the bulk flow amplitude downward. With $L_{\rm box} = 4\Gpch$, the fundamental mode corresponds to $k_{\rm min} {\sim} 1.6\times10^{-3}\,h/\mathrm{Mpc}$, ensuring that all scales relevant to the observed bulk flow excess are well sampled. A convergence test of this box-size effect, using a smaller \textsc{MultiDark} run, is provided in Appendix~\ref{app:boxsize}. The large volume also provides a sufficient number of statistically independent sub-volumes from which diverse observer environments can be drawn \citep{Hellwing2018a}. All analyses are performed at $z = 0$.

Using a numerical simulation enables the construction of a statistically meaningful sample of observer positions targeting Milky Way-like halos as centers. This minimal constraint is enforced so as to avoid sampling empty centers (voids), which would bias the sample. Hence, we require such positions to be occupied by a dark matter halo of mass about $1.5\times10^{12}\Msh$, equivalent to that of the Milky Way halo \citep[consistent with, \eg{}][]{Bland-Hawthorn2016,Wang2020}. Ultimately, $10^{5}$ independent observer positions were drawn.

Given a velocity field recentered on the observer, deriving the bulk flow of a sphere of radius $\mathcal{R}$ is straightforward by using \cref{eq:int_bf}
where the peculiar velocity field is obtained by applying a Cloud-in-cell (CIC) scheme to the dark matter particles. For the CIC, the simulation volume is divided into a uniform cubic grid of $N_{\rm grid}= 1180^3$ cells, giving a cell resolution of $3.4\Mpch$. This yields a smooth, continuous velocity field suitable for computing the bulk flow at any location in the box and for any radius $\Rl \geq 20\Mpch$, the smallest of which encloses 846 cells.

\subsection{Comparing predictions and measurements}

Measurements of the bulk flow can be compared to the predictions in two separate but consistent ways. Measurements can be compared to each simulated profile, so as to enable searching for the simulated environments that agree best with the measurements. This is done by computing the probability of a given measurement given a simulated bulk flow:
\begin{align}
    & P(\Bmeas | \Bpred) \propto  \exp\left(-\frac{1}{2} \chi^2\right), \\
    & \chi^2 = \big(\Bimeas - \Bipred\big)C_{\rm meas}^{-1}\big(\Bimeas - \Bipred\big),
    \label{eq:prob}
\end{align}
where $1 \leq i \leq n_{\rm bins}$ indexes the radial distance bins, such that $\Rl^{(i)} = i \times \Delta \Rl$, the predicted and measured bulk flow magnitudes are denoted $\Bi_{\rm pred}$ and $\Bi_{\rm meas}$ respectively, and $C_{\rm meas}$ the covariance matrix of the measurement. Note that this expression makes explicit the fact that we consider measurement uncertainties to be normal. Second, measurements may be compared to the ensemble of the simulated profiles as a whole, so as to quantify the global agreement with \LCDM{}. This value derives from \cref{eq:prob}, assuming that \LCDM{} simulated bulk flows follow a multivariate normal law
\begin{equation}
     \Bpred \sim \mathcal{N}\big(\mBpred, C_{\rm pred}\big),
\end{equation}
which results in
\begin{align}
    &P(\Bmeas \mid \mLCDM) = \int P(\Bmeas \mid \Bpred)\,P(\Bpred \mid \mLCDM)\,\d\Bpred \nonumber \\
    &\phantom{P(\Bmeas \mid \mLCDM)} \propto \exp\left(-\frac{1}{2} \mchi\right), \\
    &\mchi = \big(\Bmeas - \mBpred\big)\big(C_{\rm pred} + C_{\rm meas}\big)^{-1}\big(\Bmeas - \mBpred\big).\label{eq:chibar}
\end{align}

We note that the representation of both uncertainties and theoretical predictions by normal distributions is approximate. Indeed, the amplitude of the bulk flow is expected to follow a chi distribution with three degrees of freedom. In the context where the amplitude of the bulk flow is significantly larger than its scatter (which is observed in all cases presented here), the normal approximation is sufficient. In both cases, we report the $\chi$ value with $n_{\rm bins} = 9$ degrees of freedom, as well as the z-score, \ie{} the $\sigma$-equivalent,
\begin{equation}
    \sigma\big(\mchi\big) = {\rm CDF}_\mathcal{N}^{-1}\left(\frac{1 + {\rm CDF}_{\mchi}\big(\mchi\big)}{2}\right).
    \label{eq:sig}
\end{equation}

\subsection{Identifying cosmographic features}

Several studies have identified large-scale attractors and repellers as the primary drivers of the local bulk flow \citep[\eg{}][]{Hoffman2017a, Dupuy2019, Courtois2023a}. Whether such structures are common in \LCDM{}, or whether the local configuration is exceptional, remains an open question. While the Copernican principle teaches us that, in a statistical sense, no observer is special, this does not mean that no observer is unique. Therefore, in this section we set out to quantify which cosmographic features are shared by the (few) mock observers in the HMD simulation whose bulk flow is consistent with that measured from CF4.

To this end, correlations or empirical relations are sought between the bulk flow within a given distance and the mass distribution in shells exterior to it, since the former is primarily sourced by the gravitational pull of the latter \citep{Nusser2011a, Watkins2025}. This interaction has a priori infinite range, but is bounded in practice, as the gravitational pull decreases as $r^{-2}$ and as any \LCDM{} universe tends toward homogeneity on large scales.
We focus on the alignment between the bulk flow in a sphere of radius $\RlB$ and the gravitational influence generated by a shell contained between $\RlB$ and $\RlD$:
\begin{equation}
    \label{eq:DG_1}
    \DG(\RlB, \RlD) = \frac{\it G}{\rm \tfrac{4}{3}\pi\RlB^3} \int_{x < \RlB}  \left[ \int_{\RlB < y < \RlD} \rho(y) \frac{\vy - \vx}{|\vy - \vx|^3}\d \vy \right] \d \vx
\end{equation}
where $G$ is the gravitational constant. Considering  the gravitational potential $\Phi$ defined as
\begin{align}
    \label{eq:DG_3}
    & \Delta \Phi = 4 \pi G \rho,
\end{align}
\cref{eq:DG_1} can be rewritten as
\begin{align}
    \label{eq:DG_2}
    & \DG(\RlB, \RlD) = \frac{\rm 1}{\rm \tfrac{4}{3}\pi\RlB^3}\int_{x < \RlB}  -\nabla{\rm \Phi}(x) \d \vx.
\end{align}
This second writing is both more elegant and computationally more efficient. Indeed, the double integral of \cref{eq:DG_1} is replaced by the simple integral of \cref{eq:DG_2} and the resolution of the Poisson equation \cref{eq:DG_3}, which is trivially carried out in Fourier space.

In the context of linear theory of structure formation \citep{Peacock1999}, this quantity is proportional to the bulk flow of the sphere within $\RlB$ sourced by the distribution of matter in the shell between $\RlB$ and $\RlD$, namely
\begin{equation}\label{eq:G2b}
    \BP(\RlB, \RlD) = \frac{2f}{3H_0\Omega_{\rm M}} \times \DG(\RlB, \RlD)
\end{equation}
with $f=\Omega_{\rm M}^{0.55}$. Note that the linear approximation is loosely valid on all the scales considered in this work, while it should be carefully interpreted for $\RlB < 60 \Mpch$.

Given the absence of absolute orientation in the simulated environments, the features considered in this work are the relative angle between the bulk flow and the gravitational dipole
\begin{equation}\label{eq:align}
    \theta_{\bf D-B}(\RlB, \RlD) = \arccos\left(\frac{\DG(\RlB,  \RlD) \cdot \BF(\RlB)}{D_{\rm G}(\RlB, \RlD) B(\RlB)}\right)
\end{equation}
and the contribution of a given outer shell to the bulk flow in the inner sphere $b(\RlB, \RlD) / B(\RlB)$.
Mathematically, the results are probability distributions of a cosmographic feature $F$ (\eg{} $\theta_{\bf D-B}$) given measurements of the bulk flow, that is
\begin{align}\label{eq:feat_prob}
    P(F \mid \Bmeas) = \int_{\Bpred \sim \Lambda {\rm CDM}} P(F \mid \Bpred) P(\Bmeas \mid \Bpred) ~\delta \Bpred.
\end{align}
Each of these distributions is approximated by computing ``weighted'' summary statistics over the ensemble of cosmographic features across the observers of the \LCDM{} simulation. As an example, the expected value of $F$ reads
\begin{equation}
    \big<F \mid \Bmeas\big> = \frac{ \sum_{j=1}^{\ntobs} F_j \times w_j}{\sum_{j=1}^{\ntobs} w_j}, \quad w_j = P(\Bmeas \mid B_{{\rm pred},\, j})
\end{equation}
where the index $j$ runs over the $\ntobs = 1000$ most likely probed environments, the weight of all other environments being assumed to vanish. This choice simplifies the visualization and accelerates the numerical computation.

\section{Results: goodness of fit of the local bulk flow}\label{sec:rarity}
\subsection{Bulk flow from \ctdts} \label{sec:rar_cd26}

\begin{figure*}
    \includegraphics[width=\linewidth]{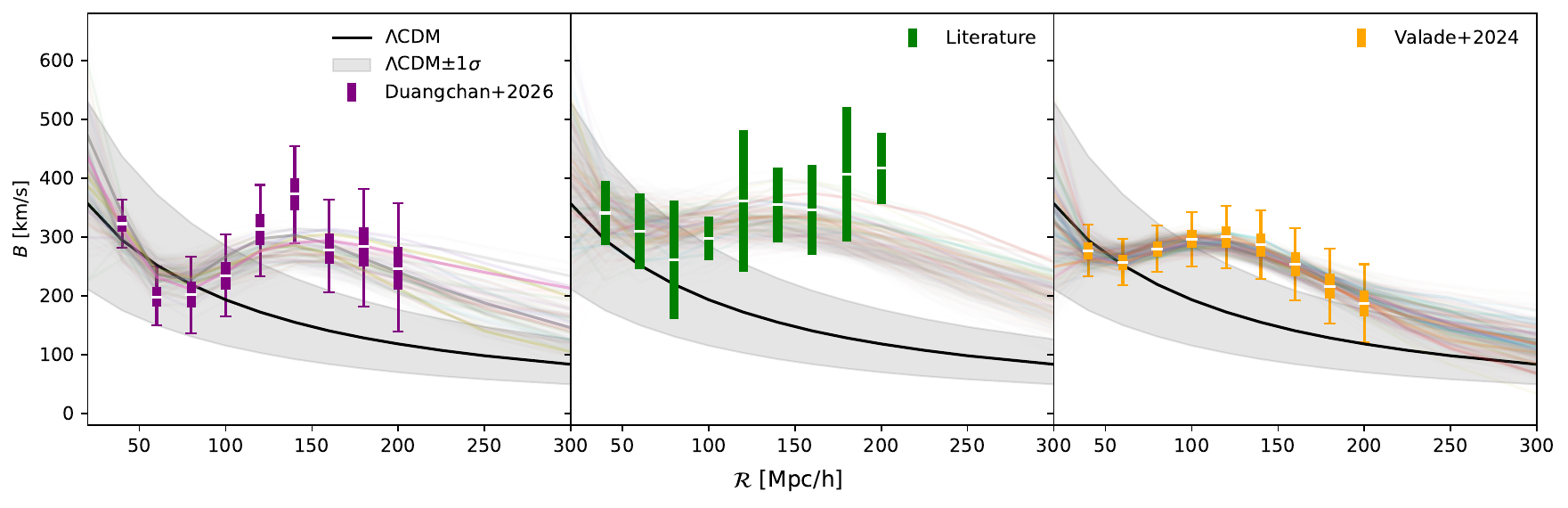}
    \caption{From left to right, the panel shows the bulk flow profiles from \ctdts, literature consensus, and \ctvtf, respectively. The colored box plot shows the measured bulk flow estimates, with the value marked by the white strip and the $\pm1\sigma$ uncertainty shown as the height of the box. The corresponding error bar shows the uncertainty expanded by a factor of three, \ie{} a $3\sigma$ interval. Each fading line represents the bulk flow profile from each mock observer in the simulation, with the transparency scaled relative to the likelihood of \cref{eq:prob}. The black line and gray shading show the \LCDM\ bulk flow prediction and its uncertainty.}
    \label{fig:sel_bf}
\end{figure*}

\Cref{fig:sel_bf} left panel presents all the \LCDM{} predicted bulk flow profiles, together with the nine constraints extracted from \ctdts. The thickness of each profile corresponds to its likelihood computed via \cref{eq:prob}. This is why only a handful of curves are visible, despite all 100,000 being plotted: most of those have exceedingly low probability according to \cref{eq:feat_prob}.  While environments were found in which the bulk flow profile follows the same qualitative dip-and-rise behavior, it is blatant that \LCDM{} struggles to accommodate the amplitude of the detected feature. Predicted profiles barely enter the $3\sigma$ envelope of the data point at $140\Mpch$. The tension is quantified by \cref{eq:chibar}, which gives $\mchi = 26$ for \ctdts, meaning that the predicted profiles are at 3.1$\sigma$ (\cref{eq:sig}) tension with the data. While ergodicity implies that a fit should eventually be found within an infinite pool of random observers, it is striking that the lowest tension found among the $10^5$ observers is $\chidof \approx 17$.

Three hypotheses may account for this tension:
\begin{enumerate}[label=(\roman*)]
    \item one or more outlying data points largely govern the tension;
    \item the measurement error corridor of the data is too narrow; or
    \item the observed bulk flow pattern is intrinsically uncommon in \LCDM{}.
\end{enumerate}

Hypothesis (i) can be probed by identifying the distance at which the bulk flow becomes inconsistent with proposed observers. \Cref{fig:sel_bf} left panel shows that the largest deviation from the \LCDM\ expectation arises from a single data point, located at $140\Mpch$. Removing this single data point dramatically decreases the $\mchi$ down to 17\footnote{with $\rm{d.o.f=8}$.}, reducing the average tension to 2.2$\sigma$. While removing this data point may be read as ``cherry picking'', we highlight that it lies at a critical distance. On the one hand, the Shapley supercluster, which has been shown to dominate the matter flow in the local Universe \citep{Valade2024, Stiskalek2026}, falls within this shell; this tends to corroborate a higher bulk flow amplitude. On the other hand, this radius is the upper boundary of the 6dFGRS-PV sample, which probes the sky in the same direction as the Shapley supercluster. Important and possibly untreated selection effects may therefore be expected, calling for this value to be taken with a grain of salt.

Hypothesis (ii) is supported by the relatively small error bars quoted by \ctdts\ compared to other estimates in the literature. Although there is no objective reason to suspect \ctdts\ incorrectly estimated error bars, we may test hypothesis (ii) by `artificially' increasing the error bars by a factor of three, bringing them from $30\kms$ to the average literature uncertainty of $100\kms$. Note that a $3\sigma$ error bar is shown in the left panel of \cref{fig:sel_bf}, as the ``whiskers'' of each data point (the box representing 1$\sigma$). In this scenario where the error is artificially inflated by a factor of three, the $\chidof$, unsurprisingly, decreases by a factor of nine, bringing down to $\mchi=9.2$ and $0.8\sigma$ agreement. In this extreme scenario, the tension is substantially reduced.

Hypothesis (iii) is examined directly in \cref{sec:align}, where the few observers admitted to the category of ``consistent bulk flows'' are characterized, and the cosmographic properties they might share, possibly fortuitously, with the local Universe are identified.

This underscores the central result of this work: the \ctdts\ bulk flow profile is in tension with \LCDM{}. The tension is not driven by the measurement uncertainties alone, but by the distinctive shape of the profile -- in particular the dip-and-rise feature peaking at ${\sim}140\Mpch$ -- which proves difficult to reproduce in the simulation.

\subsection{Consensus bulk flow from the literature} \label{sec:rar_lit}

To test whether the goodness of fit found above is specific to this single measurement, or is a more general feature of published bulk flow estimates, we now turn to the comparison with the wider consensus literature measurement. \Cref{fig:sel_bf} middle panel shows a flatter profile with a wide range of uncertainties, spanning $40\kms$ to $120\kms$. Here, it visually appears that \LCDM{} fails to accommodate the more distant measurements, notably the last constraint, for which no prediction falls within the $1\sigma$ envelope. The $\mchi=15$ of the consensus literature corresponds to a $1.7\sigma$ tension with the data. This is slightly lower than that found by \ctdts\ ($2.2\sigma$), a result of the published literature having significantly larger error bars, roughly a factor of 3 greater than \ctdts.
This quantifies the generally accepted tension in the bulk flow magnitude often emphasized in the literature e.g. in the papers mentioned in Appendix \ref{app:lit}. Three hypotheses may account for this tension:
\begin{enumerate}[label=(\roman*)]
    \item the measurements are affected by systematic biases;
    \item the measurements rely on the same problematic data; or
    \item the observed bulk flow pattern is intrinsically uncommon in \LCDM{}.
\end{enumerate}

Hypothesis (i) is visually motivated by the constant rise of the bulk flow magnitude with distance. Testing it would require a careful analysis of the methodology behind each of these measurements, which is beyond the scope of the present work. However, several known biases may cause such a spurious overestimation of the bulk flow, including spatial and flux selection effects \citep{Andersen2016a, Nusser2026, Percival2026}, constraint-placement effects \citep{Nusser2026}, mismodeling of the velocity-error distribution \citep{Watkins2015a, Hoffman2021}, subsampling increasing bulk flow magnitudes \citep{Andersen2016a} and finally issues in the self- and cross-calibration of distance indicators \citep[\resp{};][]{Dumerchat2026, Whitford2023}.

Hypothesis (ii) follows from the limited number of velocity catalogs available for making bulk flow estimates, and is a direct consequence of the last point of hypothesis (i). Four out of the five \citep{Howlett2022a,Watkins2023,Whitford2023}, bulk flow measurements beyond $140\Mpch$ rely on CF4 (or directly on its SDSS subsample), while the fifth \citep{Peery2018} relies on CF3, which is contained within CF4. These measurements are therefore fundamentally not independent, and any errors, biases or cosmic variance effects contained in the CosmicFlows catalogs propagate systematically to all of them.  Hypothesis (iii) is, again, addressed in \cref{sec:align}.

\subsection{Bulk flow from \ctvtf} \label{sec:rar_ham}

The study concludes with the bulk flow derived from the CF4-based \Hamlet{} reconstruction. The profile, presented in \cref{fig:sel_bf} right panel, remains similar to the others, with a mild dip-and-rise behavior followed by a decrease. The tension of this measurement is notably lower than for the others, with $\mchi=8.6$, corresponding to 0.7$\sigma$ tension (i.e., consistency). As for \ctdts, the tension is mostly driven by the points between $120$ and $160\Mpch$.

These results do not depart from \LCDM{} as markedly as the other datasets studied here. This is again to be attributed to the fact that the \Hamlet{} method relies on \LCDM{} to inject information where the data are not constraining; the profile is thus expected to return to a standard \LCDM{} behavior at large depth, where the data are scarcest and noisiest. That the overall behavior remains similar is nevertheless reassuring, since the modeling assumptions behind \ctvtf\ and \ctdts\ differ -- although this is not entirely surprising, as both methods are based on CF4, a caveat discussed further in \cref{sec:disc}.

\section{Gravitational dipole and bulk flow alignment}\label{sec:align}

Having quantified the goodness of fit of the measured bulk flows with respect to \LCDM{}, we now attempt to highlight the cosmographic features that are shared among the selected observers, and more precisely the interaction between the bulk flow within a sphere and the gravitational dipole due to external shells. The discussion unfolds as in the previous section: first \ctdts, then the consensus literature, and finally \ctvtf.

\begin{figure*}
    \centering
    \includegraphics[width=\linewidth]{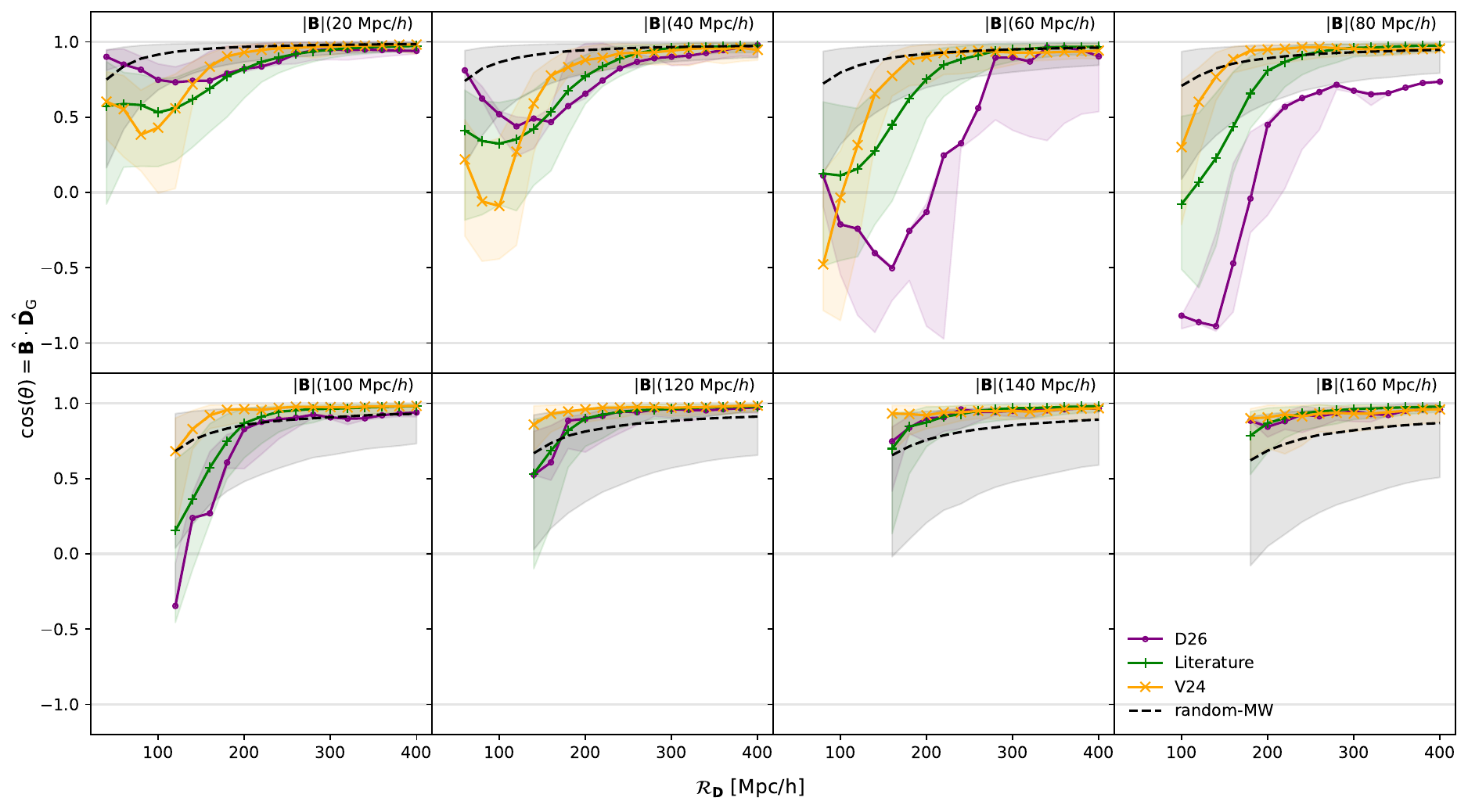}
    \caption{Alignment between the bulk flow at fixed inner radius $\Rl$ (labeled in each panel) and the gravitational dipole induced by the outer integrated shells (\cref{eq:DG_2}) of \ctdts\ (purple), literature consensus (green), and \ctvtf\ (orange), with the lines and shades showing the weighted median and its 68\% corridor. The black dashed line and shade show the median alignment and its 68\% corridor for the random Milky Way-like observers. The outer radius of the integrated shell runs along the horizontal axis. For example, $\RlD=140\Mpch$ denotes the gravitational dipole computed from the density shell starting from the given bulk flow radius (taken as the inner radius) out to $140\Mpch$.}
    \label{fig:align_bfmd}
\end{figure*}

\begin{figure*}
    \includegraphics[width=\linewidth]{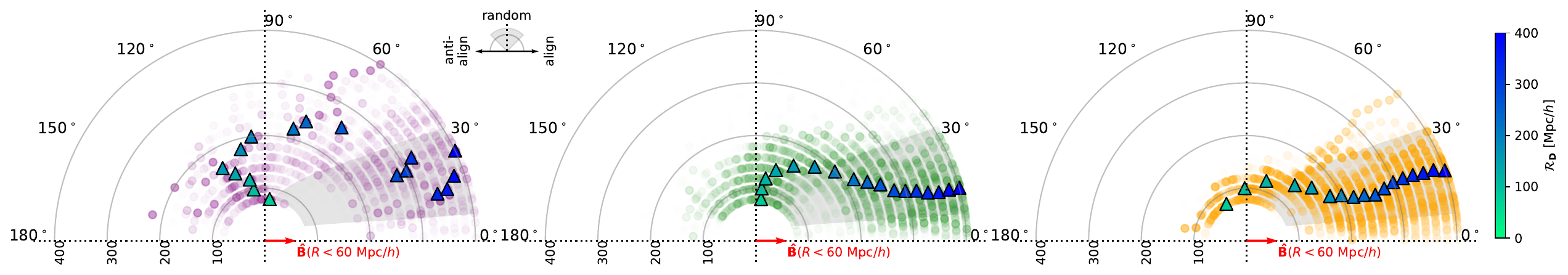}
    \caption{Alternative representation of the alignment in \cref{fig:align_bfmd}, for bulk flow within $60\Mpch$ with the gravitational dipole of the integrated shells. Each light-colored point represents the bulk flow--gravitational dipole angular separation for an observer, with the color intensity proportional to \cref{eq:prob}. From left to right, the observers are the first 1\,000 in agreement with the bulk flow magnitude of \ctdts, literature consensus, and \ctvtf, respectively. The triangles show the median of angular separation for each shell, with the outer radii of the shells given by the color bar. The gray band shows the uncertainty of the random observers.}
    \label{fig:align_clock_all}
\end{figure*}

\subsection{Observers consistent with \ctdts} \label{sec:align_d26}

We seek to examine the alignment between the bulk flow and the gravitational dipole given in \cref{eq:align} in order to gain insight on the problematic rise seen in the bulk flow measurements described above. The alignment depends on two radii: the outer radius of the sphere within which the bulk flow is computed, $\RlB$, and the outer radius of the shell within which the gravitational dipole is computed from, $\RlD$, the inner radius of the latter being fixed to $\RlB$. In each panel of \cref{fig:align_bfmd}, the distance within which the bulk flow is considered, $\RlB$, is fixed (indicated by the panel title e.g., $|\BF|(20 ~{\rm Mpc}/h)$) and the alignment is computed with respect to the external density of growing outer radii, $\RlB < \RlD \leq 400\Mpch$. Note that a random alignment corresponds to a uniform distribution ranging from $-1$ to $1$, and that perfect alignment, orthogonality, and anti-alignment read $1$, $0$, and $-1$, respectively. Medians and variances are shown.

This angle is shown for four different sets of observers. The black line and corridor correspond to the alignment computed over all randomly drawn  Milky Way observers, and constitute the baseline \LCDM{} prediction. For these observers, the alignment of the bulk flow within the sphere and the matter distribution of the surrounding shell are positively correlated, as indicated by the positive value of the median. For the bulk flow at small scales (e.g.  $|\BF|(20 ~{\rm Mpc}/h)$), the alignment approaches unity quickly, indicating that the direction of the bulk flow is set by the ``near field'' and doesn't react much to the matter distribution at large distances. Increasing the radius $\RlB$ consequently requires going to greater distances to approach an alignment of unity. The reasons involve the dynamics within a larger region and the limitation that we study the matter only in $400\Mpch$; hence, thinner shells. Consequently, the bulk motion is predominantly sourced by the matter outside the sphere, as expected from linear perturbation theory.

The reader's attention is drawn to the magenta curve and corridor, which correspond to the alignment weighted according to \cref{eq:feat_prob} applied to the measurements of \ctdts, namely by the probability of measuring $\Bmeas$ given $\Bpred$. The line represents the ``weighted'' median angle formed between the two vectors, and the corridor corresponds to the ``weighted'' 68\% inner quantiles. Here, the bulk flow on local scales, $20 - 40\Mpch$, is well aligned with the gravitational source, with the sign of non-alignment around $120<\RlD<160\Mpch$. Then, the bulk flow suddenly and gradually tends toward an anti-alignment with the gravitational dipole at around $100-140\Mpch$, before becoming aligned again.

The \ctdts-constrained signal shows the departure from \LCDM{} at around $60-80\Mpch$. To deepen the understanding of this effect, an alternative representation of the third panel of the top row in \cref{fig:align_bfmd} is shown in \cref{fig:align_clock_all}, where the individual predicted alignments are visible. In \cref{fig:align_clock_all}, the bulk flow direction of each observer is rearranged into the $+x$ direction, and the plane $\hat{n}=\hat{\bf B}\times\hat{\bf D}_{\bf G}$ is projected onto the display such that $0<\theta_{\bf D-B}<180^\circ$. In this fashion, we can show $(\RlD,\theta_{\bf D-B})$ using polar coordinates, as well as the distribution of $\theta_{\bf D-B}$ at each outer radius. The bulk flow within $60\Mpch$ appears to be orthogonal to the gravitational dipole in its immediate surroundings and, even more remarkably, anti-aligned with the gravitational dipole out to $120\Mpch$, while roughly aligning with the gravitational dipole of the larger volume out to $400\Mpch$.

\begin{figure}
    \centering
    \includegraphics[width=\linewidth]{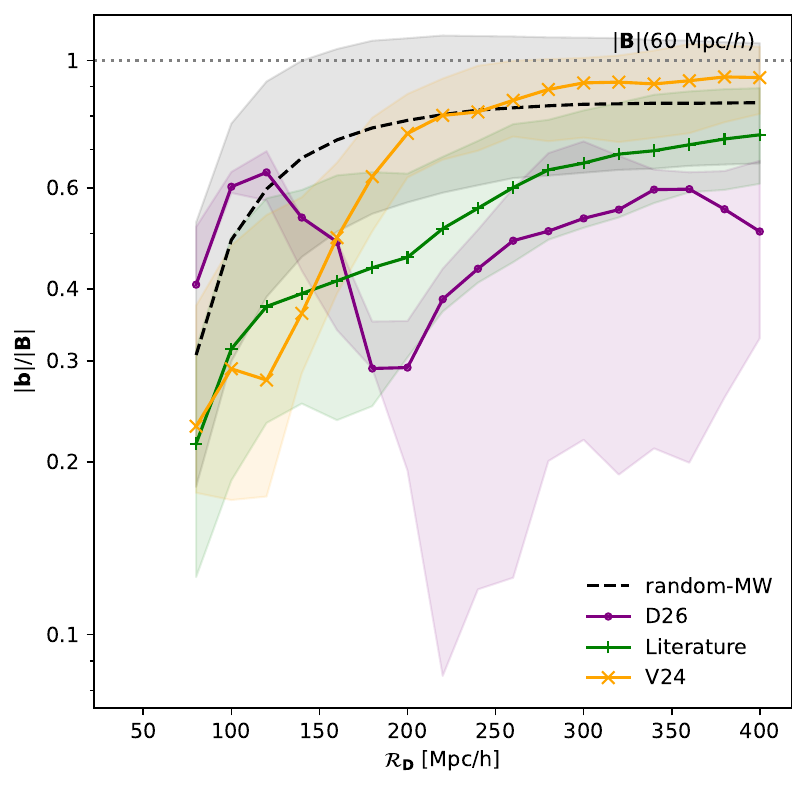}
    \caption{Fraction of the magnitude of partial bulk flow to the bulk flow at $\Rl=60\Mpch$. Each legend refers to \cref{fig:align_bfmd}.}
    \label{fig:ratio_partial_bf}
\end{figure}

Having established that the alignment between the bulk flow and the gravitational dipoles is most in tension within the $60\Mpch$ sphere, we now examine, for this configuration, how the matter distribution contributes to the bulk flow amplitude (\cref{fig:ratio_partial_bf}). The random observers show the standard behavior expected in \LCDM{}: the contribution of the cumulative outer shells grows with radius. This profile saturates below unity, at around $0.8$. It may seem surprising that the matter distribution within $400\Mpch$ does not fully account for the bulk flow within $60\Mpch$. This is explained as follows. While $b(0, \RlD)/B(\RlB)$ converges to unity for $\RlD \gg \RlB$, we consider $b(\RlB, \RlD) = b(0, \RlD) - b(0, \RlB)$, so that $b(\RlB, \RlD)/B(\RlB)$ converges to $1 - b(0, \RlB)/B(\RlB)$. In other words, the partial bulk flow sourced by the outer shells cannot converge to the total bulk flow of the inner sphere, because it always misses the contribution of the matter contained within that sphere. This is one of the most salient points of this study: Bulk flows within a given radius are not entirely due to the external mass distribution.

As in \cref{fig:align_bfmd}, the environments selected to match the bulk flow profile of \ctdts{} differ strongly from the \LCDM{} random observers. Shells between $100$ and $160\Mpch$ contribute slightly more than the average \LCDM{} prediction, which likely drives the rise in amplitude on these scales. Overall, however, the matter distribution between $60$ and $400\Mpch$ accounts for less than half of the total bulk flow amplitude within $60\Mpch$. Although the tension with \LCDM{} is not striking, this behavior is highly informative. It links the dip in the dip-and-rise bulk flow profile to an unusually strong influence of the matter contained within the sphere over which the bulk flow is measured.

Taken together, these results paint a coherent physical picture that matches closely the bulk flow profiles of \cref{fig:sel_bf}, in which the dip-and-rise feature is present. The fact that the dip in the bulk flow at ${\sim}60\Mpch$ correlates with a misalignment between the bulk flow and gravitational dipole between $60$ and $160\Mpch$ -- while the flattening of the bulk flow beyond $120\Mpch$ correlates with a realignment -- hints at the second conclusion of this paper. Namely, the dip of the bulk flow profile can be explained, within \LCDM{} simulations, by a local misalignment of the gravitational source between 60 and 160$\Mpch$ with respect to its orientation outside this region, followed by a strong alignment. This result is further discussed in \cref{sec:disc}.

\subsection{Observers consistent with the consensus literature} \label{sec:align_lit}

We next ask whether the matching observers selected against the literature profile share the same cosmographic signature as those identified from the \ctdts\ measurements. The same alignment analysis is repeated using the bulk flow estimates from the literature, represented by the green lines and corridors in \cref{fig:align_bfmd,fig:ratio_partial_bf} and in the middle panel of \cref{fig:align_clock_all}.

Consistent with the investigation of the goodness of fit of the measured bulk flow profiles above, the constraints set by the consensus literature data are not as strong as those of \ctdts\ and, notably, the dip is much shallower. The qualitative behavior remains, but with a significantly smaller amplitude. The largest disagreement is found between $\RlB=80\Mpch$ and $\RlD=100\Mpch$, where the bulk flow is almost orthogonal to the gravitational dipole. At bulk flow scales larger than $80\Mpch$, the bulk flow and gravitational dipole realign at $\RlD=200\Mpch$ and remain aligned out to the largest probed distance, namely $400\Mpch$. In \cref{fig:ratio_partial_bf}, the contribution of external matter to the bulk flow at $\RlB=60\Mpch$ is weaker than that of random observers. The behavior may arise from the flat bulk flow profile, showing less influence from the external mass. Overall, the analysis of the literature shows a very similar behavior to that of \ctdts, starting from $\RlB=100\Mpch$. Only at smaller scales, the misalignments are milder and closer to the observer, reflecting the differences in the bulk flow profiles.

\subsection{Observers consistent with \ctvtf} \label{sec:align_v24}

\begin{figure*}
    \centering
    \includegraphics[width=\linewidth]{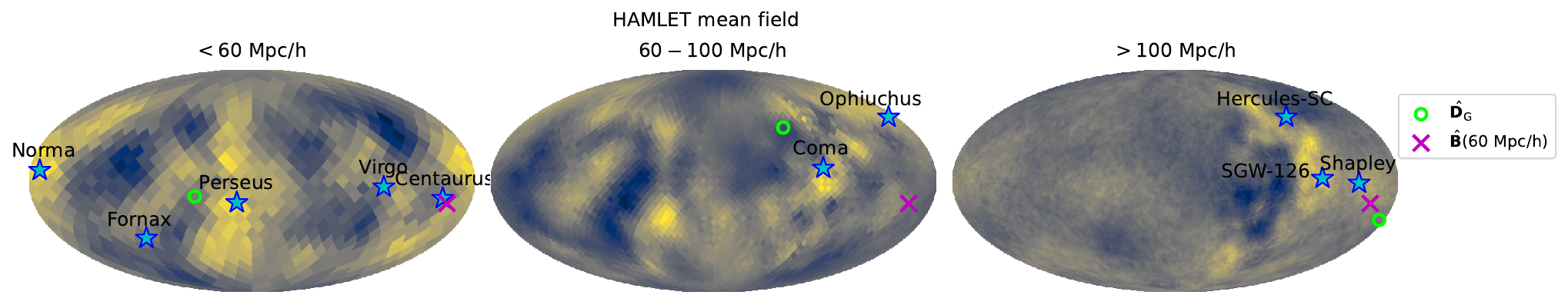}
    \caption{Projection of the overdensity field of the local Universe reconstruction from \Hamlet{}. The colors in the HEALPix map indicate overdensities (yellow) and underdensities (dark blue). The cross marks the direction of the bulk flow, while the circle marks the direction of the gravitational dipole induced by the corresponding shell. Stars mark some of the best-known cosmographic features.}
    \label{fig:af_hamlet}
\end{figure*}
The last dataset is the field reconstruction of \ctvtf, represented by the orange lines and corridors in \cref{fig:align_bfmd,fig:ratio_partial_bf} and in the rightmost panel of \cref{fig:align_clock_all}. It shows a picture very similar to that of \ctdts\, with a marked misalignment between bulk flow and gravitational dipole, though somewhat closer to the observer, namely at $60\Mpch$. The bulk flow and gravitational dipole then rapidly realign, even faster than in the case of the consensus literature. They subsequently remain well aligned, very much as for \ctdts\ and the consensus literature. We remind the reader that \ctvtf\ is a ``cosmographic reconstruction'' and is alleged to reconstruct the local universe. Its similarity with the picture identified by random observers in an unconstrained simulation is evidence for the cause of the unique shape of the bulk flow.

This resemblance is to be expected, given that \ctdts\ and \ctvtf\ are based on the same data (namely, CF4)  and share part of their observational model. Conversely, it illustrates and quantifies the impact of the \LCDM{} power spectrum used in \Hamlet{} and absent from the \ctdts\ methodology, which generally pushes toward more \LCDM{}-like profiles. As also shown in \cref{fig:ratio_partial_bf}, the ratio of \ctvtf ~is more similar to the \LCDM{}, except in the inner parts, compared to \ctdts~ which has a more irregular trend. It is, however, surprising that the difference between \ctdts\ and \ctvtf\ lies close to the observer ($40$ to $60\Mpch$), where the data are expected to be the most constraining and the impact of the \LCDM{} prior the weakest. This may be due to boundary effects arising from the $1\Gpch$ box of the \Hamlet{} reconstruction, which is known to dampen large-scale modes and to contract structures toward the interior of the box.

The reconstruction of \ctvtf\ offers more than a bare estimate of the bulk flow, as it also reconstructs the full three-dimensional distribution of matter. The results obtained for random \LCDM{} observers can therefore be reoriented onto the local Universe, leading to the last major conclusion of this work. \Cref{fig:af_hamlet} provides a sky projection of the matter distribution in three consecutive shells of the local Universe, namely within $60\Mpch$, from $60$ to $100\Mpch$, and beyond $100\Mpch$. As it appears, the matter distributions in the nearby and distant Universe are well aligned, with the Great Attractor in the local Universe and Shapley and the Sloan Great Wall further out. In the intermediate shell, the mass is more concentrated toward the CfA Great Wall and the Coma region, which is essentially orthogonal to the direction of the Great Attractor and tilted with respect to Shapley and the Sloan Great Wall.

\section{Discussion and conclusion}\label{sec:disc}

In this work, we have investigated the tension between \LCDM{} predictions and various independent measurements of the bulk flow: \cite{Duangchan2026} (\ctdts), a forward-modeling method that uses a \LCDM{} simulation-based approach to correct for systematic effects; \cite{Valade2024} (\ctvtf), a \LCDM{}-based reconstruction of the three-dimensional density and velocity fields; and finally a compilation of 16 published direct estimates of the bulk flow. Having quantified the goodness of fit of the measured bulk flows in the \LCDM{} simulation, we investigated the alignment of the bulk flow vector with its surrounding environment, known to be its primary driver. The main findings are the following:

\begin{enumerate}[label=(\roman*)]
    \item The \ctdts\ measurements of the bulk flow are in tension with \LCDM{}, at 3.1$\sigma$.
    \item An average bulk flow measurement consisting of grouping published literature is less inconsistent with the \LCDM{} model, being a mere 1.7 $\sigma$ away from the predictions. This is due to the large error bars associated with the literature values.
    \item The \LCDM{} environments found in a numerical simulation that are consistent with the measured bulk flows all point toward a peculiar alignment behavior between bulk flow and gravitational source, with a remarkable misalignment in the region from $80$ to $140\Mpch$.
    \item The unusual profile of the bulk flow amplitude can be linked to a strong contribution from the local matter distribution ($<60\Mpch$) and a weak contribution from the matter between $60$ and $400\Mpch$.
    \item The environments selected by the resemblance to bulk flow derived from \Hamlet{} reconstruction of the Local Universe show the same alignment behavior as \ctdts{} and the literature consensus. In this reconstruction only, we can identify the source of the misalignment between the gravitational dipole and bulk flow as being the massive region of the CfA wall and Coma lying around $80-100\Mpch$, which is partially misaligned with the inner massive structure of the Great Attractor (at $40\Mpch$ and outer, relatively well-aligned attractors of Shapley ($160\Mpch$) and Sloan Great Wall ($240 \Mpch$). We however highlight that the environment of each simulated observer may be different from that of the \Hamlet{} reconstruction.
    \item This work indicates that the matter distribution inside a given volume does contribute -- and possibly largely -- to the bulk flow of this same volume. This contradicts the picture within which the source of the remarkable bulk flow has to be searched in massive, distant structures.
\end{enumerate}
Furthermore:
\begin{enumerate}[label=(\roman*)]
    \item All three measurements display a similar bulk flow magnitude profile, with a dip around $80-100\Mpch$ followed by a rise toward $140-160\Mpch$. While the profiles of both \ctdts\ and \ctvtf\ then decrease, the consensus literature points toward a slight but steady increase out to $200\Mpch$.
    \item The tension stems from different depths depending on the measurement: while \ctdts\ and \ctvtf\ are mostly at odds with \LCDM{} at their peak around $160\Mpch$, the tension of the literature consensus grows with distance, as the measurements increase while the predictions decrease. Such a very conservative scenario, in which the data are ``cherry-picked'' by removing the most problematic point, or the quoted uncertainties are artificially increased, is needed to alleviate the tension.

\end{enumerate}

The stability of the magnitude profile across independent measurements, as well as the consistency of the cosmographic peculiarities extracted for the selected environments, tends to consolidate this conclusion. In the standard picture, the bulk flow of a given sphere is primarily sourced by the mass distribution outside it, so co-alignment is expected. The anti-alignment found for the selected observers implies that a compensating structure -- the CfA Great Wall and Coma, for example -- disrupts the otherwise monotonic coupling between matter and velocity toward the Great Attractor, Shapley, and the Sloan Great Wall.

We highlight that our methodology for extracting the cosmographic peculiarities of the local Universe departs from the standard field mapping of \ctvtf\ or \citet{Hoffman2017a}. Indeed, a single property of the Universe is selected -- the profile of the magnitude of the bulk flow -- on which the \LCDM{} environments are conditioned, and from which secondary cosmographic features, such as the alignment between bulk flow and gravitational dipole, are extracted. This approach makes it possible to unambiguously extract the causal relationship between the shape of the bulk flow profile and the environment.

In evaluating the goodness of fit of the bulk flow, differences between families of methods appear. While the amplitude measured by \ctdts\ and \ctvtf\ decreases beyond $160\Mpch$, that of the literature consensus continues to increase steadily. We cannot conclude whether this is due to a better treatment of systematic effects in the two former works, or to the fact that both methods rely to some extent on \LCDM{} and are thus biased toward lower disagreement where the data are weakly constraining.

The absence of orientation in the present approach -- the restriction to the magnitude of the bulk flow, and the use of unoriented random observers of a cosmological simulation -- limits the cosmographic analysis to alignments between vectors, though \Hamlet{} is then leveraged as an interface to re-anchor the findings in the local Universe. Furthermore, we restrict ourselves to the external gravitational dipole, which is known to be the primary source of the bulk flow. The approach could be pushed further, as previous works have highlighted higher-order features, such as the alignment between the velocity dipole and quadrupole \citep{Kalbouneh2026}. Last, while \citet{Hoffman2017a} pointed out that the bulk flow is driven not only by attractors but also by repellers, only the mean of gravity due to the external density shells is investigated here, which does not allow the two or multiple sources to be distinguished.

Another limitation comes from the numerical limitations of the cosmological simulation used here. Given that the bulk flow is sensitive to the very largest scales of the Universe, it is worth asking whether a larger simulation volume might yield a higher match fraction. The bulk velocity distribution shown in Appendix~\ref{app:boxsize} demonstrates a clear box-size suppression at large scales, and the \textsc{MultiDark} box was specifically chosen to avoid this pathology. Nevertheless, the observed bulk flow sits far in the tail of the simulated distribution at the critical scale of ${\sim}140\Mpch$. This suggests that the discrepancy is not primarily a finite-volume artifact but rather lies elsewhere.

The key caveat of modern estimates of the bulk flow is the small number of independent datasets available. On one hand, it is remarkable that such deep estimates are achievable. On the other hand, all measurements beyond $160\Mpch$ rely on a single dataset, namely the SDSSv component of CF4. All methods thus inherit the potential errors and systematic issues of this catalog, which alone lowers the credibility of the tension on the bulk flow. A zero-point error in the SDSSv catalog would create a spurious radial flow, which could be interpreted as a bulk flow in the direction of SDSS. However, such an error would leave the tension untouched: the SDSS catalog is mostly oriented toward the $+$SGY axis, orthogonal to the preferred direction of the bulk flow, namely $-$SGX. The tension appears to be essentially stemming from the 6dFGRSv catalog, as demonstrated in \citet{Nusser2026b}. Yet, this does not indicate whether this bulk flow is real, \ie{} sourced by structures covered only by 6dFGRSv, or spurious, \ie{} due to unhandled biases pertaining only to this dataset.

These findings motivate the use of the data products of the next generation of wide-field peculiar velocity surveys. In the coming years, data from the Dark Energy Spectroscopic Instrument \citep[DESI;][]{Saulder2023} and the 4MOST Hemisphere Survey \citep[4HS;][]{Taylor2023} will dramatically expand both the depth and the sky coverage of peculiar velocity compilations, providing the closest approximation yet to a full-sky measurement of the bulk flow.
Hence, these surveys are poised to be decisive in resolving whether the observed excess is a genuine challenge to \LCDM\ or an artifact of incomplete sky sampling, provided that the full relativistic redshift--distance relation \citep{Davis2014a} is applied consistently across the resulting compilations.

\begin{acknowledgements}

CD acknowledges financial support from the DPST Scholarship, Thailand. AV has been supported by the Agence Nationale de la Recherche of the French government through the program ANR-21-CE31-0016-03 and by the Israel Science Foundation grant ISF 1358/18. NIL acknowledges funding from the European Union Horizon Europe research and innovation program (EXCOSM, grant No.101159513). The MultiDark Database used in this paper and the web application providing online access to it were constructed as part of the activities of the German Astrophysical Virtual Observatory as a result of a collaboration between the Leibniz-Institute for Astrophysics Potsdam (AIP) and the Spanish MultiDark Consolider Project CSD2009-00064. The Bolshoi and MultiDark simulations were run on the NASA’s Pleiades supercomputer at the NASA Ames Research Center. The MultiDark-Planck (MDPL) and the BigMD simulation suite have been performed in the Supermuc supercomputer at LRZ using time granted by PRACE. Plots are made with Python libraries: \textit{Healpy} and \textit{Matplotlib}, together with calculations using \textit{NumPy} and \textit{SciPy}.
\end{acknowledgements}

\bibliographystyle{bibtex/aa}
\bibliography{main}

\begin{appendix}
\nolinenumbers

\section{Consensus bulk flow measurement from the literature}
\label{app:lit}

\begin{figure}[ht]
    \centering
    \includegraphics[width=\linewidth]{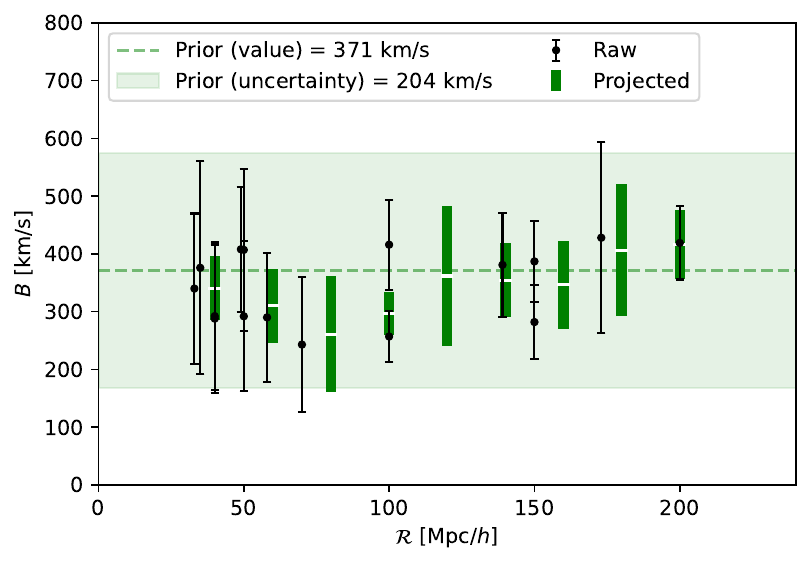}
    \caption{Consensus bulk flow and its ingredients.}
    \label{fig:app_litbf}
\end{figure}

In order to circumvent the difficulty posed by the specificity of each published measurement, each pair of value and uncertainty is interpreted as defining a normal law. A Gaussian Process Emulator is used \citep{Rasmussen2006}, so as to extract a consensus in the regions probed by several works and to interpolate -- reasonably -- the constraints in empty regions. A Gaussian correlation function of the bulk flow magnitude is defined as
\begin{equation}
    K(\Rl_a, \Rl_b) = K_0^2 \exp \left(-\frac{\left(\Rl_a - \Rl_b\right)^2}{2 \sigma_K^2}\right),
    \label{eq:ker}
\end{equation}
and the projection onto the regular segmentation reads

\begin{align}
    & B_{\rm seg} = \bar{B} + \bm{K}_{\rm sm} \big( \bm{K}_{\rm mm} + \Sigma_{\rm meas}\big)^{-1} (B_{\rm meas} - \bar{B}), \\
    & C_{\rm seg} = \bm{K}_{\rm ss} -  \bm{K}_{\rm sm} \big( \bm{K}_{\rm mm} + \Sigma_{\rm meas}\big)^{-1}  \bm{K}_{\rm sm}^t,
    \label{eq:wf}
\end{align}
where $B_{\rm seg}$ is the vector of bulk flow values projected onto the regular segmentation, $\sigma^2_{\rm seg}={\rm diag}(C_{\rm seg})$ the vector of associated variances, $B_{\rm meas}$ the vector of measured values, and $\bar{B}$ a user-defined recentering value. The matrix $\bm{K}_{\rm ss}$ is the self-correlation matrix of the regular segmentation, $\bm{K}_{\rm sm}$ the cross-correlation matrix between the regular segmentation and the measurements, $\bm{K}_{\rm mm}$ the self-correlation matrix of the measurements, and $\Sigma_{\rm meas}$ a diagonal matrix containing the squared measurement uncertainties. We note that Gaussian Process Emulators and Wiener filtering are tightly related techniques \citep{Wiener1930}.
The amplitude $K_0$ is set to the largest uncertainty in the sample, $K_0 = 200\kms$; $\sigma_K$ is set to the bin width, $\sigma_K = 20 \Mpch$; and $\bar{B}$ is set to the mean measured value, $\bar{B} = 370\kms$. This methodology is thus entirely data-driven and unrelated to the \LCDM{} prediction. We have checked that varying these hyperparameters within a reasonable range does not strongly affect the results.
\begin{table*}[t]
    \caption{Values of bulk flow used to construct the consensus literature.}
    \centering
    \small
    \begin{tabular}{lcccc}
    \hline
    Authors & Data & Method & $\Rl$ [Mpc/$h$] & $B(\Delta B)$ [km/s] \\ \hline
    \citet{Ma2011} & COMPOSITE & ML & 33 & 340(130) \\
    \citet{Qin2021} & CF4TF & $\eta$ML & 35 & 376(184) \\
    \citet{Hong2014} & 2MTF & $\chi^2$-min & 40 & 292(128) \\
    \citet{Qin2018} & 2MTF+6dFGSv & $\eta$ML & 40 & 288(128) \\
    \citet{Whitford2023} & CF4 & Kaiser ML & 49 & 408(108) \\
    \citet{Watkins2009} & COMPOSITE & MV-09 & 50 & 407(141) \\
    \citet{Watkins2015a} & CF2 & MV-09 & 50 & 292(130) \\
    \citet{Ma2014} & SFI++ & ML & 58 & 290(112) \\
    \citet{Scrimgeour2016} & 6dFGSv & Kaiser MV & 70 & 243(116) \\
    \citet{Feldman2010} & COMPOSITE & MV-09 & 100 & 416(78) \\
    \citet{Nusser2011a} & SFI++ & ASCE & 100 & 257(44) \\
    \citet{Howlett2022a} & SDSSv & Kaiser ML & 139 & 381(90) \\
    \citet{Watkins2023} & CF4 & MV-18 & 150 & 387(70) \\
    \citet{Peery2018} & CF3 & MV-18 & 150 & 282(64) \\
    \citet{Whitford2023} & CF4 & MV-18 & 173 & 428(165) \\
    \citet{Watkins2023} & CF4 & MV-18 & 200 & 419(63) \\ \hline
    \end{tabular}
    \label{tab:lit-bulkflow}
    \tablefoot{ML -- Maximum Likelihood; $\eta$ -- logarithmic distance ratio; Kaiser ML -- Maximum likelihood of \citet{Kaiser1988}; MV -- Minimum variance method explained in \citet{Watkins2009} and \citet{Peery2018}, ASCE -- All Space Constrained Estimate \citep{Nusser2011a}}
\end{table*}

\newpage
\section{Fidelity of the simulated bulk flows}\label{app:boxsize}

While using numerical simulations gives us access to dark matter halos and thus enables us to select realistic Milky Way-like observers, it comes with the difficulty that such simulations do not perfectly reproduce the bulk flow on the largest scales. There are two reasons for this: first the numerical accuracy of the integration of the particles' motions and second, the finiteness of the box. To test both issues, we first compare the simulated predictions to analytical predictions from linear theory -- which should agree on the scales above a few dozen Mpc/$h$ -- and by comparing with bulk flows derived from an even smaller box.

\begin{figure*}[t]
    \centering
    \includegraphics[width=0.45\textwidth]{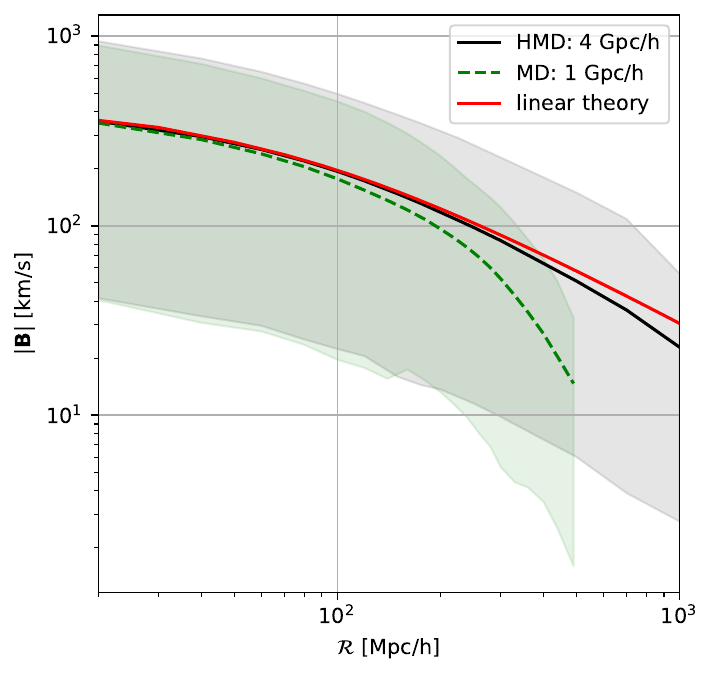}
    \includegraphics[width=0.5\textwidth]{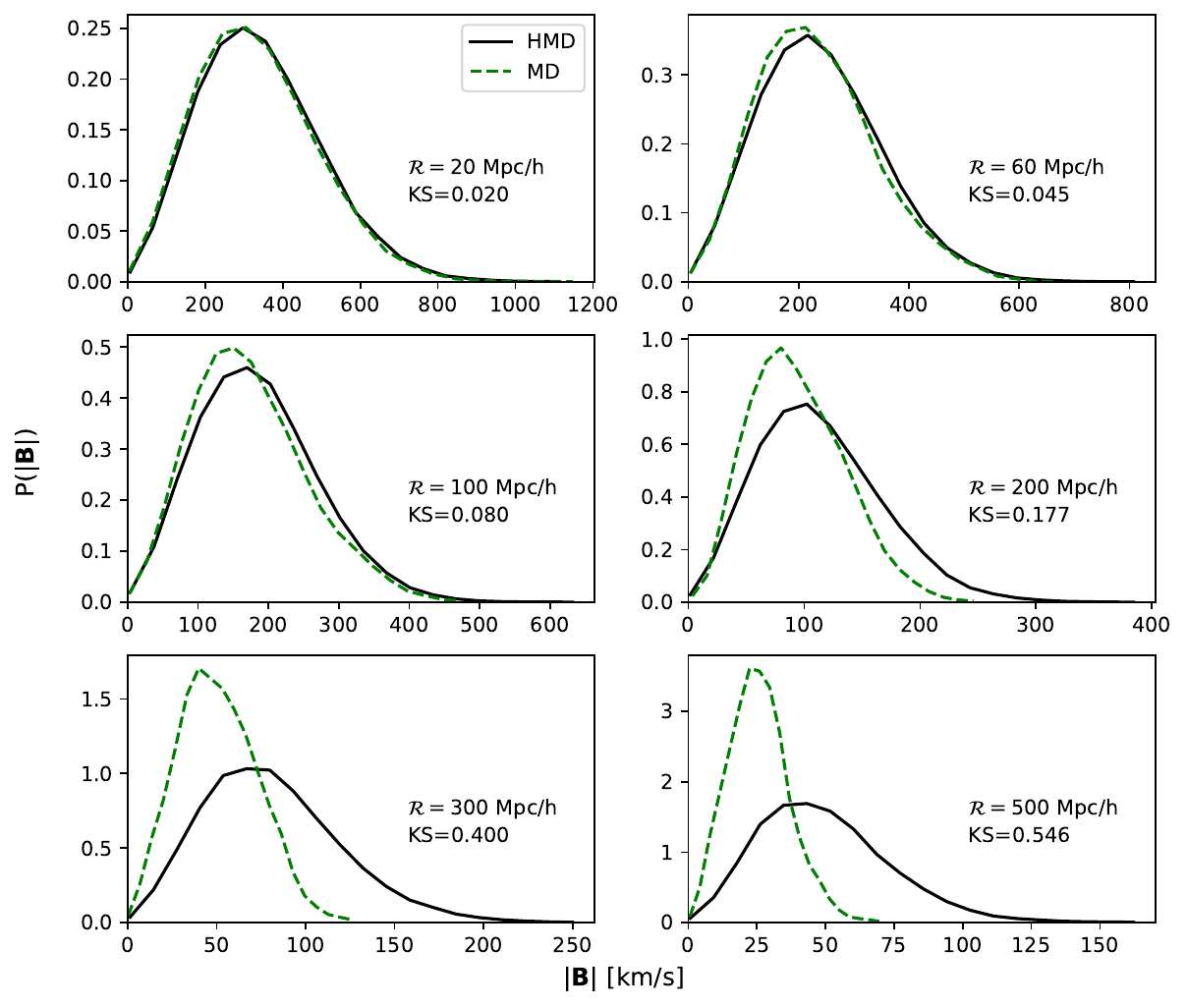}
    \caption{Bulk velocity distribution at different scales, comparing the smaller (green) and larger (black) simulation boxes, together with the linear theory prediction (red). The left panel shows the median and $\pm1\sigma$ quantile. The right panel, with six subpanels, shows the distribution at each selected radius.}
    \label{fig:p_B}
\end{figure*}

In the context of linear theory, the correlation function of components $\alpha$ and $\beta$ of the bulk flow evaluated on concentric spheres of radii $\Rl_1$ and $\Rl_2$, both centered on the same observer reads:
\begin{align}
   &\big<B_\alpha(\Rl_1), B_\beta(\Rl_2)\big> = \frac{(H_0 f)^2 \delta^K_{\alpha \beta}}{6 \pi^2}   \int_0^\infty W(\Rl_1, k) W(\Rl_2, k) P(k) {\rm d} k \\
   &W(\Rl, k) = 3 \frac{\sin(k\Rl) - k\Rl \cos(k\Rl)}{(k\Rl)^3}
\end{align}
where $\delta^K$ is the Kronecker symbol, $W(\Rl, k)$ is the Fourier transform of the top-hat window of radius $\Rl$ and $P(k)$ is the matter-matter power spectrum. The bulk flow result is plotted in \cref{fig:p_B}.

In addition, we compare the bulk flow in different box sizes of the \textsc{MultiDark} suites. These simulation runs were produced by the same simulation code and cosmology. The differences here are the box size, particle, and mass resolution. The bulk flow in \cref{fig:p_B} from the smaller box is suppressed by the boundary condition. For each box, we draw $10^5$ random observer positions and compute $P(|B(\mathcal{R})|)$ at fixed $R$. We quantify the agreement between the two boxes using a two-sample Kolmogorov--Smirnov (KS) test on the bulk velocity distribution $P(|B|)$ at fixed $R$. The KS statistic increases monotonically with scale, from ${\rm KS}=0.020$ at $\mathcal{R}=20\Mpch$ to ${\rm KS}=0.546$ at $R=500\Mpch$, reflecting the progressive loss of large-scale power in the $1\Gpch$ box as $R$ approaches and exceeds a significant fraction of $L_{\rm box}$.

At $\mathcal{R}=100\Mpch$, the two boxes remain in good agreement (${\rm KS}=0.080$), but by $R=200\Mpch$ the distributions diverge substantially (${\rm KS}=0.177$), with the smaller box's distribution shifted to systematically lower $|\bf B|$ and lacking the high-velocity tail. The critical scale identified in \cref{sec:method}, $R\sim140\Mpch$, falls within this transition region -- close enough to the well-converged regime ($R\lesssim
100\Mpch$) that we do not expect \textsc{HugeMultiDark} itself to suffer comparable suppression at this scale, but a caveat is that the box-size dependence is not negligible there.
\begin{table}[ht]
    \centering
    \caption{The \textsc{MultiDark} simulation specification.}
    \begin{tabular}{cccc}
         Simulation & $L_{\rm box}$ & $N_{\rm particle}$ & $m_{\rm particle}$ \\
         & [Gpc/$h$] & & [M$_\odot/h$] \\ \hline
        \textsc{HugeMultiDark} & 4 & $4096^3$ & $10^{10.9}$ \\
        \textsc{MultiDark} & 1 & $3840^3$ & $10^{9.2}$
    \end{tabular}
    \label{tab:multidark}
\end{table}

\end{appendix}

\end{document}